\pdfoutput=1
\documentclass[aps,prd,twocolumn,superscriptaddress,nofootinbib,floatfix]{revtex4-2}

\usepackage[T1]{fontenc}
\usepackage{mathptmx}
\usepackage{amsmath,amssymb,bm}
\usepackage{graphicx}
\usepackage{booktabs}
\usepackage{placeins}
\usepackage{xcolor}
\usepackage[colorlinks=true,linkcolor=blue,citecolor=blue,urlcolor=blue]{hyperref}

\begin{document}

\title{Probing Finite-Temperature Hadron--Quark Phase Transitions with Kilohertz QPOs in Short Gamma-Ray Bursts}

\author{Yong-Jia Huang}
\email{huangyj@pmo.ac.cn}
\affiliation{Key Laboratory of Dark Matter and Space Astronomy, Purple Mountain Observatory, Chinese Academy of Sciences, Nanjing 210033, China}
\affiliation{RIKEN Center for Interdisciplinary Theoretical and Mathematical Sciences (iTHEMS), RIKEN, Wako 351-0198, Japan}
\author{Bo Gao}
\affiliation{Key Laboratory of Dark Matter and Space Astronomy, Purple Mountain Observatory, Chinese Academy of Sciences, Nanjing 210033, China}
\author{Shao-Peng Tang}
\affiliation{Key Laboratory of Dark Matter and Space Astronomy, Purple Mountain Observatory, Chinese Academy of Sciences, Nanjing 210033, China}
\author{Yi-Zhong Fan}
\email{yzfan@pmo.ac.cn}
\affiliation{Key Laboratory of Dark Matter and Space Astronomy, Purple Mountain Observatory, Chinese Academy of Sciences, Nanjing 210033, China}
\affiliation{School of Astronomy and Space Science, University of Science and Technology of China, Hefei, Anhui 230026, China}

\date{\today}

\begin{abstract}
The nature of hot, dense nuclear matter remains an open question. Binary neutron star mergers directly access this regime, but their kilohertz post-merger gravitational waves lie beyond current detector sensitivity. Pairing dual kilohertz quasi-periodic oscillations (QPOs) in the short gamma-ray bursts GRB~910711 and GRB~931101B with 100 multi-messenger-calibrated numerical-relativity simulations yields a self-consistent hypermassive neutron star (HMNS) interpretation. Under this mode assignment, non-parametric equation-of-state posteriors and HMNS stability limits give cosmological redshifts ($z\approx0.21,\,0.32$) and isotropic gamma-ray energies ($E_{\gamma,\mathrm{iso}}\sim4.9\times10^{49}\,\mathrm{erg}$) characteristic of merger-driven short bursts. Joint two-QPO inference limits sustained upward shifts of the dominant post-merger frequency $f_2$ above the baseline to $\Delta f_2\le+283\,\mathrm{Hz}$ ($95\%$ credibility), while the narrow observed $f_2$ widths (quality factors $Q_{\log}\ge20$) constrain continuous $f_2$ drift below $\sim200\,\mathrm{Hz}$ and disfavor a prominent two-peak $f_2$ structure. Together, these bounds provide the first tentative observational constraint disfavoring strong finite-temperature first-order hadron--quark phase transitions.
\end{abstract}

\maketitle

\section{Introduction}

Determining how hadronic matter deconfines into quark matter across temperature $T$ and baryon number density $n_B$ is a central goal of strong-interaction physics. Lattice quantum chromodynamics (QCD) and relativistic heavy-ion collisions establish a smooth crossover at low baryon chemical potential, whereas the cold, dense transition remains unknown. Chiral effective field theory ($\chi$EFT) anchors nuclear interactions up to $\sim1\text{--}2\,n_0$ ($n_0\simeq0.16\,\mathrm{fm}^{-3}$), while perturbative QCD supplies an asymptotic high-density boundary. Between these limits, gravitational-wave tidal measurements, NICER pulse-profile modeling, and massive-pulsar timing constrain the dense-matter equation of state (EOS)~\cite{Abbott2017,Miller2019,Riley2019,Miller2021,Riley2021}. Non-parametric inferences bridging $\chi$EFT to perturbative QCD give $R_{1.4}=11.55^{+0.50}_{-0.39}\,\mathrm{km}$ and $\Lambda_{1.4}=272^{+96}_{-55}$~\cite{Han:2022rug,Tang:2025xib,Huang:2026jgl,HuangBaiotti2026,Huang:2026rkc,Tang:2026wtl}, revealing a sound-speed peak followed by extended softening. Cold, static neutron-star observations alone cannot distinguish a smooth hadron--quark crossover from a first-order phase transition (1PT) occurring either below the central densities of the lightest neutron stars~\cite{Hensh:2024onv} or above those probed in stable stars, nor can they directly access the finite-temperature transition region.

Binary neutron star (BNS) mergers access the missing $(n_B,T)$ domain by compressing shock-heated matter inside a differentially rotating hypermassive or supramassive neutron star (HMNS or SMNS)~\cite{Bauswein2012,Bernuzzi2015,Takami2015,BausweinStergioulas2015,Rezzolla:2016nxn,Breschi2019}. Remnant dynamics excite a dominant quadrupolar $m=2$ oscillation ($f_2\sim2\text{--}4\,\mathrm{kHz}$) and a quasi-radial $m=0$ mode ($f_0\sim1\,\mathrm{kHz}$). Multi-messenger conformity weighting across 82 smooth numerical-relativity (NR) models reduces the calibrated $f_2(M_{\rm NS},\Lambda)$ scatter to $\sigma_{f_2}=102.3\,\mathrm{Hz}$~\cite{HuangBaiotti2026} (see also Refs.~\cite{Kedia:2022nns,Sun:2026bhs}). Strong finite-temperature 1PTs can instead trigger prompt black-hole collapse~\cite{Ecker:2024kzs} or shift $f_2$ upward by hundreds of Hz, whereas weak, higher-order, or crossover transitions can remain subtle or hidden within the baseline scatter and EOS degeneracies~\cite{Most2019,Bauswein2019,Weih2020,Blacker2020,Prakash2021,Haque:2022dsc,Fujimoto:2022xhv,Fujimoto:2024ymt,Tsokaros:2024wgb,BlackerSurvey2025,Hammond:2025kki,Chatterjee:2025zrh}. Direct post-merger gravitational-wave measurements at these frequencies, however, remain challenging for current detectors~\cite{Punturo2010,Reitze2019,Martynov2019,Prakash:2023afe}.

Short gamma-ray bursts (sGRBs), established as BNS-merger counterparts by GW170817 and GRB~170817A~\cite{Abbott2017GRB}, provide a complementary electromagnetic window. Archival BATSE Time-Tagged Event searches uncovered dual kilohertz QPOs in GRB~910711 ($\nu_0=1113^{+7}_{-8}\,\mathrm{Hz}$, $\nu_2=2649^{+6}_{-7}\,\mathrm{Hz}$) and GRB~931101B ($\nu_0=877^{+6}_{-8}\,\mathrm{Hz}$, $\nu_2=2612^{+9}_{-8}\,\mathrm{Hz}$)~\cite{Chirenti:2023dzl,Guedes:2024zkh,Huang:2025ixe}. A single peak cannot separate source frequency from cosmological redshift. Identifying both peaks with remnant modes cancels redshift via their ratio and enables two complementary 1PT tests. The two-mode frequencies probe sustained offsets $\Delta f_2$, while matched-noise quality factors $Q$ probe continuous frequency drift, with burst fluences used downstream as an energetic check.

\section{HMNS Interpretation}

\begin{figure*}[tbp]
\centering
\includegraphics[width=0.76\textwidth]{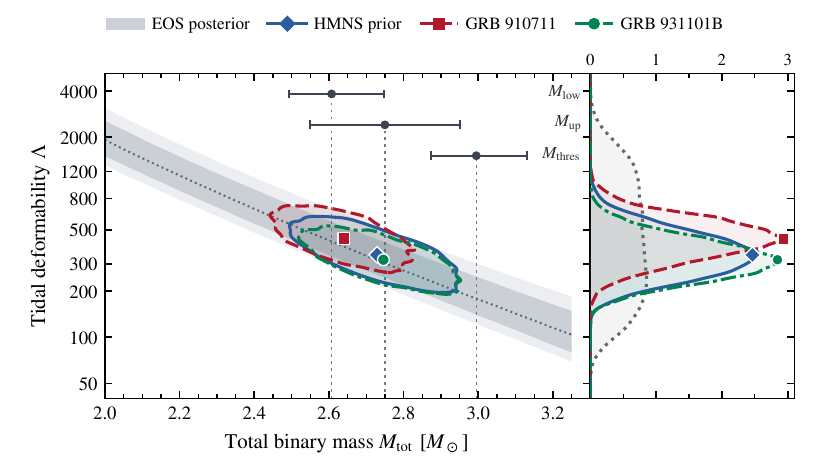}
\caption{The distribution of $M_{\rm tot}$ and $\Lambda(M_{\rm tot}/2)$ from non-parametric EOS posteriors~\cite{Huang:2026jgl}. Gray bands show $68\%$/$90\%$ EOS posterior intervals. Solid blue, dashed red, and dash-dotted green contours give the HMNS prior and the joint baseline projections ($\Delta f_2=0$) for GRB~910711 and GRB~931101B, respectively, each enclosing $68\%$ density in $(M_{\rm tot},\log_{10}\Lambda)$. The right panel gives their marginal $\Lambda$ distributions.}
\label{fig:hmns_bracket}
\end{figure*}

A short-lived HMNS accounts naturally for the observed timing~\cite{Most:2023sft}. Both upper peaks exceed the $\sim1.6\,\mathrm{kHz}$ Keplerian limit for uniform rigid rotation~\cite{Tang:2025rjy}, the hard ($>100\,\mathrm{keV}$) emission is strongly modulated with a fractional rms amplitude of $30\text{--}47\%$~\cite{Chirenti:2023dzl,Guedes:2024zkh}, and the bursts end within $T_{90}=14\text{--}34\,\mathrm{ms}$, matching the tens-of-milliseconds damping timescale of post-merger oscillations. In the following, we show that this HMNS identification is also quantitatively consistent with the inferred cosmological redshifts, isotropic gamma-ray energies, and spectral coherence of both bursts.

Weighted EOS realizations from the non-parametric multi-messenger posterior~\cite{Huang:2026jgl} determine the maximum nonrotating mass $M_{\rm TOV}$, its radius $R_{\rm TOV}$, the maximum compactness $C_{\rm TOV}\equiv GM_{\rm TOV}/(c^2R_{\rm TOV})$, and tidal deformability $\Lambda(M_{\rm NS})$ at equal component mass $M_{\rm NS}=M_{\rm tot}/2$. Requiring $M_{\rm low}<M_{\rm tot}<M_{\rm up}$ selects short-lived HMNS remnants above the long-lived SMNS limit $M_{\rm low}$ and below $M_{\rm up}=M_{\rm thres}-\Delta M_{\rm crit}$, where the offset $\Delta M_{\rm crit}$ below the prompt-collapse threshold $M_{\rm thres}$ ensures sufficiently long-lived remnants to sustain detectable $f_2$ emission,
\begin{align}
M_{\rm low}&=(1.203+\delta_{\rm SMNS})M_{\rm TOV}+\Delta M_{\rm rad},\nonumber\\
M_{\rm thres}&=\left(a-\frac{b}{1-c\,C_{\rm TOV}}\right)M_{\rm TOV}+\delta_{\rm thres},\nonumber\\
M_{\rm up}&=M_{\rm thres}-\Delta M_{\rm crit}.
\label{eq:thresholds}
\end{align}
We adopt the uncertainty of the SMNS mass limit with $\delta_{\rm SMNS}\sim\mathcal N(0,0.022^2)$~\cite{Breu2016}, radiated and ejected mass-energy loss $\Delta M_{\rm rad}\sim U[0.05,0.10]\,M_\odot$, the general-relativistic prompt-collapse parameters $b=1.01$, $c=1.34$, $a=2b/(2-c)\simeq3.06$, and $\delta_{\rm thres}\sim\mathcal N(0,(0.05\,M_\odot)^2)$~\cite{Koppel:2019pys}, together with the mass difference for the no-$f_2$ threshold $\Delta M_{\rm crit}\sim U[0,0.5]\,M_\odot$~\cite{Hensh:2024onv}. Drawing $M_{\rm tot}\sim U[2.00,3.25]\,M_\odot$, $12.59\%$ of binaries fall inside the stability window, giving the HMNS prior $M_{\rm tot}=2.73^{+0.17}_{-0.15}\,M_\odot$ (comparable with that found in Ref.~\cite{Fan:2023spm}) and $\Lambda(M_{\rm NS})=344^{+152}_{-101}$, as displayed in Fig.~\ref{fig:hmns_bracket}.

The simulation catalog contains 100 equal-mass simulations (95 at thermal index $\Gamma_{\rm th}=2$ and five matched runs at $\Gamma_{\rm th}=1.6$) spanning hadronic, quark--hadron crossover, cold 1PT, polytropic, and statistical EOSs~\cite{Takami2015,Rezzolla:2016nxn,Huang:2022mqp,Hensh:2024onv,HuangBaiotti2026} (Appendix~\ref{sec:nr_dataset}). We extract $f_0$ from detrended maximum rest-mass density or minimum lapse tracks, and take the skewed-Gaussian mean $f_{2m}$ of the logarithmic gravitational-wave strain spectrum~\cite{Huang:2022mqp,HuangBaiotti2026} (Appendix~\ref{sec:frequency_data}). With $x_M=M_{\rm NS}/M_\odot-1.4$ and $x_\Lambda=\ln(\Lambda/272)$, the regressions are
\begin{align}
\bar f_2&=(3487.3-2982.0x_M-871.0x_\Lambda)\,\mathrm{Hz},\nonumber\\
\bar f_0&=(1182.5-1379.0x_M-176.0x_\Lambda)\,\mathrm{Hz}.
\label{eq:joint_plane}
\end{align}
We use tidal-conformity weights across the 82 $f_2$ models ($\sigma_{f_2}=102.3\,\mathrm{Hz}$) following Ref.~\cite{HuangBaiotti2026} and equal weights across the 76 models with available $f_0$ ($\sigma_{f_0}=107.9\,\mathrm{Hz}$), accounting for their residual correlation ($\rho_{20}=-0.414$) and six-dimensional regression covariance in the joint likelihood (Appendix~\ref{sec:calibration}).

\section{Redshift and Energetic Consistency}

A single observed QPO satisfies $\nu_m=f_m/(1+z)$, leaving source-frame frequency and cosmological redshift degenerate. Because expansion scales both frequencies identically, the observed ratio $r\equiv\nu_2/\nu_0=f_2/f_0$ is independent of redshift. For GRB~910711 and GRB~931101B, the measured ratios $2.380\pm0.017$ and $2.978\pm0.026$ fall squarely within the $5\text{--}95\%$ range ($2.17\text{--}3.27$) of the NR catalog, supporting the post-merger origin. We then evaluate a simultaneous two-mode likelihood over the HMNS mass range using the baseline universal relations of Eq.~\eqref{eq:joint_plane},
\begin{align}
(1+z)\nu_0&=\bar f_0(M_{\rm NS},\Lambda)+\epsilon_0,\nonumber\\
(1+z)\nu_2&=\bar f_2(M_{\rm NS},\Lambda)+\Delta f_2+\epsilon_2,
\label{eq:shift_model}
\end{align}
where $(\epsilon_0,\epsilon_2)$ accounts for the correlated NR calibration scatter, regression-parameter covariance, and QPO frequency measurement uncertainties (Appendix~\ref{sec:calibration}). At the first step, we set $\Delta f_2=0$ (following the baseline $\bar f_2$ relation) with a flat prior $z\sim U[0,1.2]$. For GRB~910711, this yields $M_{\rm tot}=2.64^{+0.15}_{-0.12}\,M_\odot$, $\Lambda(M_{\rm NS})=438^{+160}_{-121}$, $z=0.21^{+0.08}_{-0.09}$. For GRB~931101B, it gives $M_{\rm tot}=2.75^{+0.15}_{-0.13}\,M_\odot$, $\Lambda(M_{\rm NS})=320^{+125}_{-84}$, $z=0.32^{+0.08}_{-0.09}$ (Table~\ref{tab:summary}). Neither inferred binaries are left outside the EOS-informed HMNS boundary ($M_{\rm tot}=2.73^{+0.17}_{-0.15}\,M_\odot$, $\Lambda=344^{+152}_{-101}$), and both redshifts fall within the typical observed range for cosmological sGRBs~\cite{Berger2014}.

\begin{figure}[tbp]
\centering
\includegraphics[width=\columnwidth]{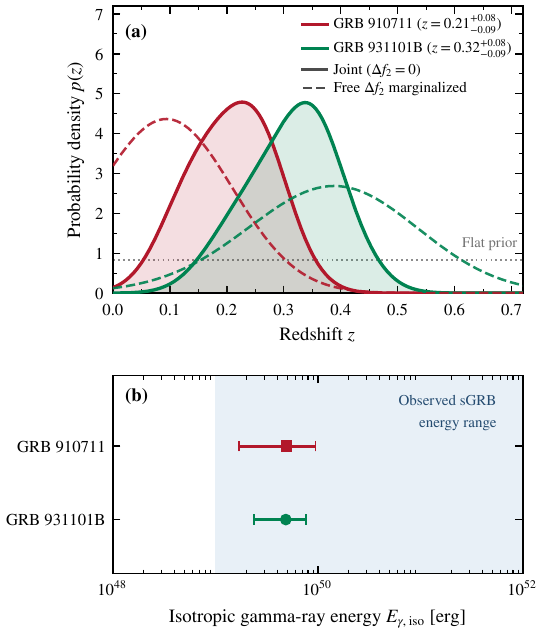}
\caption{Joint two-mode redshift and observer-band energetics. (a) Marginal $p(z)$ under $z\sim U[0,1.2]$ for the joint baseline fit ($\Delta f_2=0$, solid, $z=0.21^{+0.08}_{-0.09}$ for GRB~910711 and $0.32^{+0.08}_{-0.09}$ for GRB~931101B) and free-$\Delta f_2$ marginalization (dashed, $0.12^{+0.10}_{-0.08}$ and $0.39^{+0.15}_{-0.15}$). (b) Observer-band ($>20\,\mathrm{keV}$) $E_{\gamma,\mathrm{iso}}$ ($68\%$ intervals) for each burst from its joint baseline distance and catalog fluence via Eq.~\eqref{eq:eiso}, compared with the empirical $10^{49}\text{--}10^{52}\,\mathrm{erg}$ sGRB range~\cite{Berger2014}.}
\label{fig:redshift_eiso}
\end{figure}

Allowing a free anomalous shift $\Delta f_2\sim U[-1600,1600]\,\mathrm{Hz}$ yields broader posteriors centered at $z=0.12^{+0.10}_{-0.08}$ for GRB~910711 and $z=0.39^{+0.15}_{-0.15}$ for GRB~931101B [dashed curves in Fig.~\ref{fig:redshift_eiso}(a)]. This difference reflects how each mode informs the redshift inference. When $\Delta f_2=0$ is enforced, both $\nu_0$ and $\nu_2$ jointly constrain $(M_{\rm NS},\Lambda,z)$, so the lower frequency ratio of GRB~910711 ($\nu_2/\nu_0=2.380$) favors stiffer $\Lambda=438$, slightly lower mass, a higher source-frame $\bar f_0$, and hence a larger redshift ($0.21$) with smaller uncertainty, whereas GRB~931101B ($\nu_2/\nu_0=2.978$) favors slightly softer $\Lambda=320$ and lower $z$ ($0.32$). Once $\Delta f_2$ is marginalized freely, $\nu_2$ decouples from $(M_{\rm NS},\Lambda,z)$ and redshift is determined almost entirely by the quasi-radial relation $\bar f_0$ and the HMNS prior.

\begin{table*}[tbp]
\centering
\caption{Observed BATSE QPO frequencies, simultaneous two-mode baseline inference ($\Delta f_2=0$) with implied observer-band energies, and single-event free-$\Delta f_2$ constraints. Entries give medians with $68\%$ credible intervals.}
\label{tab:summary}
\begin{ruledtabular}
\begin{tabular}{lccccccc}
 & \multicolumn{2}{c}{BATSE inputs} & \multicolumn{4}{c}{Baseline fit ($\Delta f_2=0$)} & Free-$\Delta f_2$ fit \\
\cmidrule(lr){2-3}\cmidrule(lr){4-7}\cmidrule(lr){8-8}
Event & $\nu_0\,[\mathrm{Hz}]$ & $\nu_2\,[\mathrm{Hz}]$ & $M_{\rm tot}\,[M_\odot]$ & $\Lambda(M_{\rm NS})$ & $z$ & $E_{\gamma,\mathrm{iso}}\,[10^{49}\,\mathrm{erg}]$ & $\Delta f_2\,[\mathrm{Hz}]$ \\
\midrule
GRB~910711 & $1113\pm7.5$ & $2649\pm6.5$ & $2.64^{+0.15}_{-0.12}$ & $438^{+160}_{-121}$ & $0.21^{+0.08}_{-0.09}$ & $4.9^{+4.5}_{-3.2}$ & $-393^{+318}_{-300}$ \\
GRB~931101B & $877\pm7.0$ & $2612\pm8.5$ & $2.75^{+0.15}_{-0.13}$ & $320^{+125}_{-84}$ & $0.32^{+0.08}_{-0.09}$ & $4.9^{+2.8}_{-2.5}$ & $+247^{+418}_{-420}$ \\
\end{tabular}
\end{ruledtabular}
\end{table*}

Gamma-ray fluences enter nowhere in deriving these remnant masses, tidal deformabilities, or redshifts. Using catalog $>20\,\mathrm{keV}$ fluences $S_\gamma=4.3\times10^{-7}\,\mathrm{erg\,cm^{-2}}$ for GRB~910711 and $1.8\times10^{-7}\,\mathrm{erg\,cm^{-2}}$ for GRB~931101B~\cite{Chirenti:2023dzl} alongside Planck 2018 flat $\Lambda$CDM cosmology~\cite{Planck2020}, each baseline-fit redshift draw yields an isotropic gamma-ray energy
\begin{equation}
E_{\gamma,\mathrm{iso}}=\frac{4\pi d_L^2(z)}{1+z}S_\gamma .
\label{eq:eiso}
\end{equation}
Equation~\eqref{eq:eiso} gives $E_{\gamma,\mathrm{iso}}=4.9^{+4.5}_{-3.2}\times10^{49}\,\mathrm{erg}$ for GRB~910711 and $4.9^{+2.8}_{-2.5}\times10^{49}\,\mathrm{erg}$ for GRB~931101B (Table~\ref{tab:summary}). Both bursts independently fall cleanly inside the empirical $10^{49}\text{--}10^{52}\,\mathrm{erg}$ isotropic-energy band of cosmological sGRBs with host redshifts~\cite{Berger2014} [Fig.~\ref{fig:redshift_eiso}(b)], well within the $\sim10^{52}\,\mathrm{erg}$ remnant magnetic-energy budget~\cite{Jiang:2026prr}. Together with the consistent mode ratios and HMNS stability parameters, this energetic agreement provides self-consistent support for an HMNS origin for both bursts.

\section{Spectral Coherence}

We independently analyze the BATSE Time-Tagged Event data and reproduce the QPO results (Appendix~\ref{sec:batse_repro}). Because post-merger gravitational-wave spectra are usually analyzed in logarithmic effective strain ($\log_{10}$ amplitude, in dex)~\cite{Huang:2022mqp}, we adopt the same logarithmic coordinate and define the log-spectral $Q$ via the full width at half maximum as $Q_{\log}\equiv\nu_2/\mathrm{FWHM}$ (Appendix~\ref{sec:log_psd_Q}). On this scale, the BATSE upper peaks have $\mathrm{FWHM}=132^{+40}_{-32}\,\mathrm{Hz}$ and $91^{+35}_{-28}\,\mathrm{Hz}$, giving $Q_{\log}=20.1^{+6.4}_{-4.7}$ for GRB~910711 and $Q_{\log}=28.7^{+12.8}_{-8.0}$ for GRB~931101B at prominences $A_2\simeq0.40\,\mathrm{dex}$ above the white-noise baseline (compared with linear-power quality factors $Q_{\rm lin}\approx51$ and $93$).

\begin{figure}[tbp]
\centering
\includegraphics[width=0.98\columnwidth]{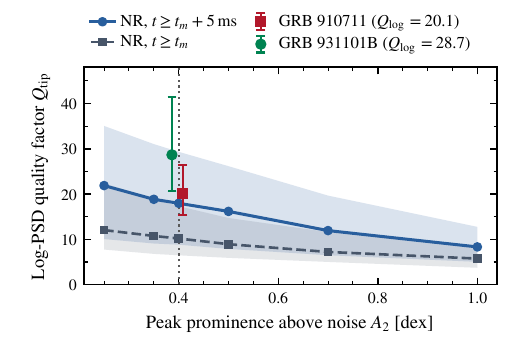}
\caption{Matched-noise spectral coherence across NR waveforms compared with BATSE short bursts. Quality factor $Q_{\rm tip}$ is plotted against peak prominence $A_2$ for delayed post-merger windows ($t\ge t_m+5\,\mathrm{ms}$, solid blue) and full post-merger intervals ($t\ge t_m$, dashed), alongside BATSE GRB~910711 ($Q_{\log}=20.1$) and GRB~931101B ($Q_{\log}=28.7$) near $A_2=0.40\,\mathrm{dex}$ (vertical dotted line).}
\label{fig:coherence_companion}
\end{figure}

These high $Q_{\log}$ values appear at first sight to conflict with noiseless log-PSD fits $Q_{\rm nl}$ for post-merger gravitational waves, whose medians are $\sim5\text{--}9$. However, in a noiseless log-PSD the peak rises $\sim1.2\text{--}1.5\,\mathrm{dex}$ above the continuum, so its half-height lies $\sim0.6\text{--}0.75\,\mathrm{dex}$ below the peak. By contrast, at the observed BATSE prominence $A_2=0.40\,\mathrm{dex}$, half-height in log-PSD isolates only the upper peak above $28.5\%$ of peak linear power. Applying identical BATSE Fourier binning and a $0.40\,\mathrm{dex}$ white-noise floor across all 100 NR waveforms lifts the delayed-window ($t\ge t_m+5\,\mathrm{ms}$) median to $Q_{\rm tip}=18.0\,[8.8,29.3]$ (median $Q_{\rm lin}=48.3$ in linear power), overlapping both BATSE bursts (Fig.~\ref{fig:coherence_companion}).

Because both observed $f_2$ signals exhibit a single narrow peak ($Q_{\log}\ge20$) at a prominence of $0.40\,\mathrm{dex}$ above the noise floor, they limit how strongly $f_2$ can evolve. Continuous frequency drift broadens the peak and drives $Q_{\rm tip}$ below the observed $Q_{\log}$, reaching $Q\sim15\text{--}17$ at $300\,\mathrm{Hz}$ and $Q\approx10$ at $500\,\mathrm{Hz}$, which restricts continuous drift to $\lesssim200\,\mathrm{Hz}$. A delayed 1PT with a sharp $\Delta f_{\rm PT}=500\,\mathrm{Hz}$ jump (such as Weih \textit{et al.}~\cite{Weih2020}) instead behaves according to its transition timing. If comparable power is emitted before and after the jump, the spectrum either splits into two resolved peaks separated by $\sim500\,\mathrm{Hz}$, or blends into a single broad peak with $Q\le6\text{--}10$ for $\Delta f_{\rm PT}=250\text{--}800\,\mathrm{Hz}$, both inconsistent with our measured narrow peaks (Appendix~\ref{sec:log_psd_Q}).

\section{Constraint on Finite-Temperature Phase Transitions}

\begin{figure}[tbp]
\centering
\includegraphics[width=\columnwidth]{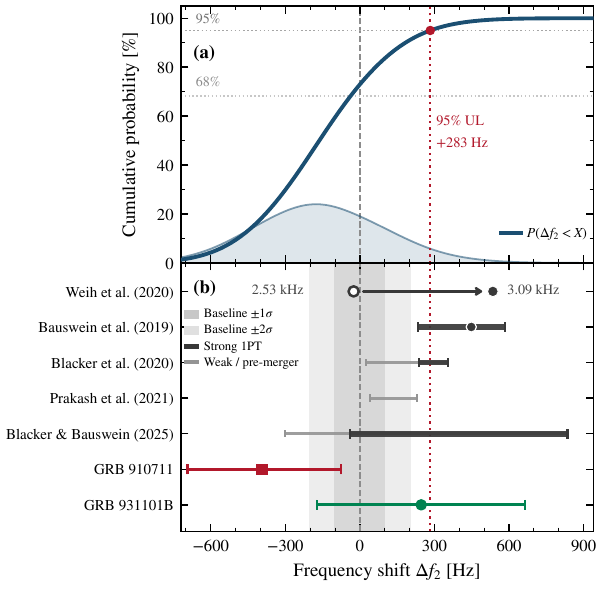}
\caption{Common frequency-shift constraint and transition scales. (a) Cumulative posterior $P(\Delta f_2<X)$ for the equal-weight radial calibration (solid navy, $95\%$ upper limit $+283\,\mathrm{Hz}$), with pale rescaled density, $68\%$ and $95\%$ thresholds, and crimson dotted upper limit. (b) $\Delta f_2$ with $68\%$ intervals for GRB~910711 (red square, $-393\,\mathrm{Hz}$) and GRB~931101B (green circle, $+247\,\mathrm{Hz}$), $\pm1\sigma$ and $\pm2\sigma$ bands for the NR results, and baseline-labeled literature 1PT scales (Weih $-25$ to $+535\,\mathrm{Hz}$, $2.53\to3.09\,\mathrm{kHz}$, Bauswein $+232$ to $+582\,\mathrm{Hz}$ with DD2F-SF-1 at $+448\,\mathrm{Hz}$, Blacker $+239$ to $+355\,\mathrm{Hz}$ with thin extension to $+24$, Prakash $+40$ to $+230\,\mathrm{Hz}$, and Blacker and Bauswein strong and weak). Bold (thin) segments mark strong or triggered (weak, Gibbs, pre-merger) 1PTs.}
\label{fig:1pt_exclusion}
\end{figure}

To measure a sustained phase-transition shift $\Delta f_2$ relative to the calibrated baseline, we evaluate the joint two-mode likelihood of Eq.~\eqref{eq:shift_model} over the HMNS mass range under an uninformative flat prior $\Delta f_2\sim U[-1600,1600]\,\mathrm{Hz}$, marginalizing over $M_{\rm NS}$, $\Lambda$, $z\sim U[0,1.2]$, and the error covariance of $(\epsilon_0,\epsilon_2)$ (Appendix~\ref{sec:calibration}). Fitted individually with the joint $(\nu_0,\nu_2)$ likelihood, GRB~910711 yields $\Delta f_2=-393^{+318}_{-300}\,\mathrm{Hz}$ and GRB~931101B yields $\Delta f_2=+247^{+418}_{-420}\,\mathrm{Hz}$. Because both remnants occupy the same narrow HMNS mass window, we combine them under a common sustained shift $\Delta f_2$. This joint fit gives $\Delta f_2=-163^{+268}_{-256}\,\mathrm{Hz}$ and a primary one-sided $95\%$ upper bound of $\Delta f_2\le+283\,\mathrm{Hz}$ (Fig.~\ref{fig:1pt_exclusion}), with $98.7\%$ of the posterior lying below the representative strong-1PT shift of $+448\,\mathrm{Hz}$ (\texttt{DD2F-SF-1}~\cite{Bauswein2019}).

Our calibration relies on equal-mass simulations with $\Gamma_{\rm th}=2.0$, whose two approximations affect this bound differently. Adopting $\Gamma_{\rm th}=2.0$ is conservative for the $f_2$ baseline, because realistic finite-temperature EOSs have lower thermal pressure ($\Gamma_{\rm th,eff}\approx1.5\text{--}1.8$ for hadronic matter~\cite{Bauswein2010Thermal,BlackerThermal2023}) and produce more compact remnants with higher $f_2$. By contrast, binary mass-ratio effects enter post-merger fits as a secondary correction~\cite{Breschi2024,Topolski2024}, but need not be conservative. At fixed $M_{\rm tot}$, moderate asymmetry ($q=M_2/M_1\approx0.75\text{--}0.9$~\cite{Andrews:2020irt}) increases the effective tidal deformability $\tilde\Lambda$ by only $1\text{--}6\%$, far smaller than the EOS prior width. Combining this tidal change with explicit asymmetry terms in unequal-mass fits lowers $f_2$ by $\sim50\text{--}100\,\mathrm{Hz}$~\cite{Breschi2024,Topolski2024}, relaxing our $95\%$ upper limit linearly to $+336\text{--}386\,\mathrm{Hz}$ (Appendix~\ref{sec:transfer_checks}).

Figure~\ref{fig:1pt_exclusion}(b) compares our bound against NR predictions, grouped into strong merger-triggered 1PTs (bold) and weak or pre-merger transitions (thin) (Appendix~\ref{sec:sensitivity}). Strong 1PTs drive the remnant more compact and push $f_2$ upward by hundreds of Hz, spanning $+232\text{--}582\,\mathrm{Hz}$ in Ref.~\cite{Bauswein2019}, $+239\text{--}355\,\mathrm{Hz}$ in Ref.~\cite{Blacker2020}, $+535\,\mathrm{Hz}$ for the double-peak of Ref.~\cite{Weih2020}, and up to $+835\,\mathrm{Hz}$ for $\Delta n_B\ge0.6\,n_0$ transitions in Ref.~\cite{BlackerSurvey2025}. By contrast, weak transitions, Gibbs mixed-phase models~\cite{Prakash2021} ($+40\text{--}230\,\mathrm{Hz}$), and pre-merger hybrid stars~\cite{BlackerSurvey2025} yield modest shifts within the baseline scatter. Much of the strong-transition regime therefore exceeds our $+283\,\mathrm{Hz}$ bound, disfavoring strong finite-temperature 1PTs with large upward $f_2$ shifts while remaining compatible with smooth crossovers, weak 1PTs, or a low-density 1PT.

\section{Conclusion}

Pairing $\nu_0$ with $\nu_2$ under a flat redshift prior resolves the host-redshift degeneracy and yields a self-consistent HMNS interpretation, with cosmological redshifts ($z\approx0.21,\,0.32$) and isotropic energies ($\sim4.9\times10^{49}\,\mathrm{erg}$) typical of merger-driven sGRBs. With matched noise applied, the simulated post-merger gravitational-wave spectra yield quality factors (median $Q_{\rm tip}=18.0$) consistent with the observed QPOs ($Q_{\log}\simeq20.1,\,28.7$). These high quality factors constrain continuous $f_2$ drift below $\sim200\,\mathrm{Hz}$ and disfavor a prominent two-peak $f_2$ structure. Independently, joint two-mode inference limits sustained upward shifts to $\Delta f_2\le+283\,\mathrm{Hz}$ at $95\%$ credibility (or $+336\text{--}386\,\mathrm{Hz}$ with moderate mass asymmetry). Together, these complementary bounds yield the first, though tentative, observational constraint that disfavors strong finite-temperature first-order hadron--quark phase transitions, while remaining compatible with smooth crossovers or weak 1PTs. This analysis can be further improved and tested by another event with well-measured host-galaxy redshifts, simulations for finite-temperature 1PTs predicting both $f_0$ and $f_2$, and next-generation gravitational-wave observatories~\cite{Punturo2010,Reitze2019,Martynov2019,Prakash:2023afe}.

\begin{acknowledgments}
This work is supported by the National Natural Science Foundation of China under Grants No.~12588101, No.~12233011, and No.~12303056, the Project for Young Scientists in Basic Research (No.~YSBR-088) of the Chinese Academy of Sciences, and the Postdoctoral Fellowship Program of China Postdoctoral Science Foundation (GZC20241915).
\end{acknowledgments}

\appendix

\section{Extraction of \texorpdfstring{$f_0$ and $f_2$}{f0 and f2} from Numerical-Relativity Simulations}
\label{sec:frequency_data}

The quasi-radial oscillation is extracted from the time evolution of either the maximum rest-mass density ($\rho_{\max}$) or the minimum lapse function ($\alpha_{\min}$), whereas the dominant quadrupolar mode is measured from the gravitational-wave strain, providing two independent simulation observables.

\subsection{Maximum density and quasi-radial frequency}
\label{sec:density_extraction}

\begin{figure*}[tb]
\centering
\includegraphics[width=0.92\textwidth]{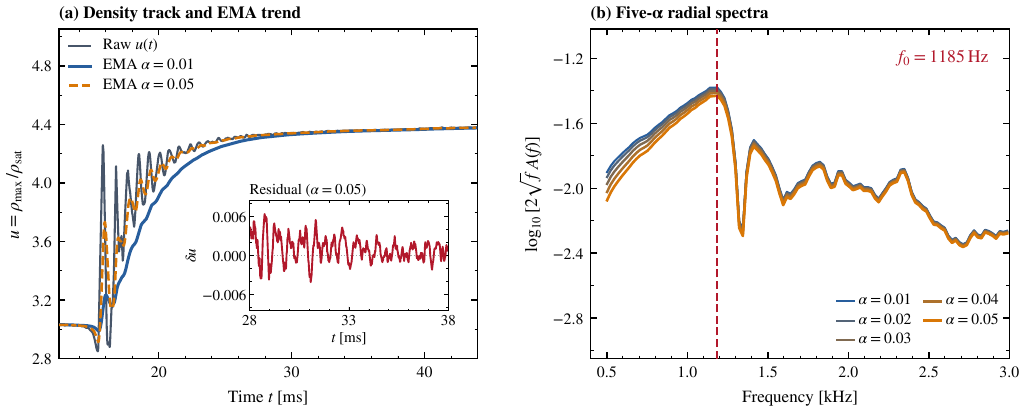}
\caption{Extraction of the quasi-radial frequency $f_0$ for a representative hadronic simulation (Togashi $1.35+1.35\,M_\odot$, $\Gamma_{\rm th}=2$, $\Lambda=380.6$). (a) Rest-mass density track $u=\rho_{\max}/\rho_{\rm sat}$ with EMA trends ($\alpha=0.01$ and $0.05$) and the detrended residual oscillation ($\alpha=0.05$). (b) Frequency-weighted Fourier spectra $\log_{10}[2\sqrt{f}A(f)]$ across all five smoothing factors, recovering $f_0=1185\,\mathrm{Hz}$.}
\label{fig:S1_extraction_demo}
\end{figure*}

\begin{figure*}[tb]
\centering
\includegraphics[width=0.82\textwidth]{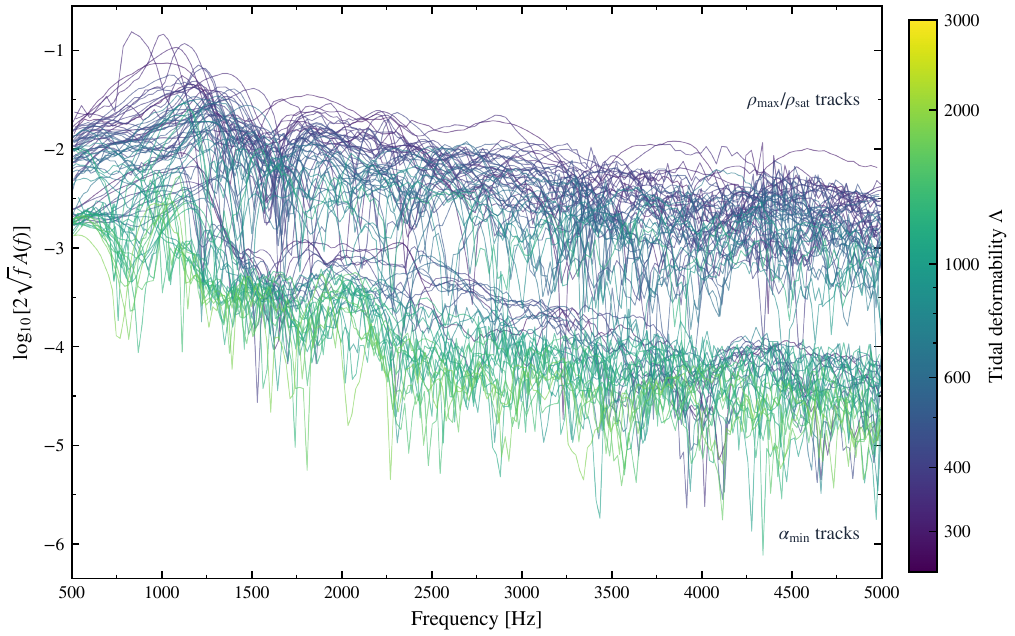}
\caption{Quasi-radial spectra for all 80 available $\rho_{\max}$ and $\alpha_{\min}$ time series after truncation and detrending, colored logarithmically by tidal deformability $\Lambda$.}
\label{fig:S1_f0_spectra}
\end{figure*}

From each simulation we take the uniformly sampled post-merger time series $u_n=u(t_n)$ ($n=0,\dots,N-1$, sampling step $\Delta t$) of either the normalized maximum rest-mass density $\rho_{\max}(t)/\rho_{\rm sat}$ (with $\rho_{\rm sat}=2.7\times10^{17}\,\mathrm{kg\,m^{-3}}$, corresponding to $n_0\simeq0.16\,\mathrm{fm}^{-3}$) or the minimum lapse function $\alpha_{\min}(t)$. For each track, initialized at $\bar u_0=u_0$, we subtract a forward exponential moving average (EMA) trend $\bar u_n$ with smoothing factor $\alpha_{\rm EMA}$ to isolate the oscillation residual $\delta u_n$,
\begin{equation}
 \bar u_n=(1-\alpha_{\rm EMA})\bar u_{n-1}+\alpha_{\rm EMA} u_n,\qquad
 \delta u_n=u_n-\bar u_n ,
 \label{eq:sm_ema_trend}
\end{equation}
and evaluate the frequency-weighted Fourier amplitude over $f_k=k/(N\Delta t)$,
\begin{align}
 A(f_k)&=\Delta t\left|\sum_{n=0}^{N-1}\delta u_n e^{-2\pi i kn/N}\right|,\nonumber\\
 f_{\rm pk}(\alpha_{\rm EMA})&=\operatorname*{arg\,max}
                   \sqrt{f_k}\,A(f_k).
 \label{eq:sm_f0_extract_full}
\end{align}
We search all positive bins for $\rho_{\max}$ tracks and $f_k>600\,\mathrm{Hz}$ for $\alpha_{\min}$ data, testing five smoothing factors $\alpha_{\rm EMA}\in\{0.01,0.02,0.03,0.04,0.05\}$ (labeled $\alpha$ in Fig.~\ref{fig:S1_extraction_demo}). Tracks whose peak shifts by more than $100\,\mathrm{Hz}$ across $\alpha_{\rm EMA}$ fail stability screening and are excluded. Figure~\ref{fig:S1_extraction_demo} illustrates this extraction for a representative hadronic simulation (Togashi $1.35+1.35\,M_\odot$), showing the flat detrended residual and a stable peak at $f_0=1185\,\mathrm{Hz}$. In total, 80 simulations yield usable quasi-radial spectra (30 from $\alpha_{\min}$ and 50 from $\rho_{\max}$, shown in Fig.~\ref{fig:S1_f0_spectra}).

\subsection{Dominant post-merger frequency \texorpdfstring{$f_2$}{f2} from gravitational-wave strain}
\label{sec:strain_extraction}

For the 82-model $f_2$ baseline we adopt the calibrated $f_{2m}$ values (denoted $f_{2,\rm mean}$ in Refs.~\cite{Huang:2022mqp,Hensh:2024onv,HuangBaiotti2026}) from Huang and Baiotti~\cite{HuangBaiotti2026}, extracted with the logarithmic effective-strain skewed-Gaussian procedure of Huang \textit{et al.}~\cite{Huang:2022mqp}. Adopting the $(\ell,m)=(2,2)$ strain polarizations $h_+$ and $h_\times$ (obtained via two fixed-frequency integrations when simulations output the Weyl scalar $\Psi_{4,22}$), we apply a $0.25$ Tukey window and a $30\,\mathrm{Hz}$ high-pass filter, defining $\tilde h_{+,\times}(f)=\int h_{+,\times}(t)e^{-i2\pi f t}\,dt$ for $f\ge30\,\mathrm{Hz}$ (and $0$ for $f<30\,\mathrm{Hz}$). Following the notation of Ref.~\cite{Huang:2022mqp}, the root-mean-square strain amplitude $\tilde h(f)$ and logarithmic effective power spectral density $\tilde h_{\rm eff}(f)$ are
\begin{align}
 \tilde h(f)&\equiv\sqrt{\frac{|\tilde h_+(f)|^2+|\tilde h_\times(f)|^2}{2}},\nonumber\\
 \tilde h_{\rm eff}(f)&\equiv\log_{10}\!\left[2\tilde h(f)f^{1/2}\right].
 \label{eq:strain_spectrum}
\end{align}

To remove the inspiral continuum prior to fitting the post-merger peaks, Ref.~\cite{Huang:2022mqp} models the inspiral contribution $\tilde h_{\rm insp}(f)$ as a power law below the binary contact frequency $f_{\rm cont}=C^{3/2}/(2\pi M_{\rm NS})$ (in geometric units $G=c=1$, where $C=GM_{\rm NS}/(c^2R)$ is the isolated stellar compactness) smoothly joined to an exponential decay above $f_{\rm cont}$,
\begin{equation}
 \tilde h_{\rm insp}(f)=
 \begin{cases}
  c_0\log_{10}f+c_1, & f<f_{\rm cont},\\
  c_0\log_{10}f+c_2+c_3 f, & f\ge f_{\rm cont},
 \end{cases}
 \label{eq:gw_background}
\end{equation}
with continuity $c_2=c_1-c_3 f_{\rm cont}$, yielding the post-merger spectrum $\tilde h_{\rm post}(f)=\tilde h_{\rm eff}(f)-\tilde h_{\rm insp}(f)$.

The post-merger peaks ($f_1$, $f_2$, and $f_3$ when resolved) are then fitted simultaneously by symmetric Gaussians for the sidebands and a skewed Gaussian $S_2(f)$ for the dominant peak~\cite{Huang:2022mqp,Hensh:2024onv},
\begin{align}
 S(f)&=A_1 e^{-\frac{(f-F_1)^2}{2W_1^2}}+S_2(f)+A_3 e^{-\frac{(f-F_3)^2}{2W_3^2}},\nonumber\\
 S_2(f)&=A_2 e^{-\frac{(f-F_2)^2}{2W_2^2}}
 \int_{-\infty}^{\alpha_2\frac{f-F_2}{W_2}}e^{-\frac{t^2}{2}}\,dt ,
 \label{eq:skew_model}
\end{align}
omitting the $f_3$ term when unresolved. Here $A_i$, $W_i$, and $F_i$ describe the height, width, and location of each peak, while $\alpha_2$ controls the skewness of the dominant peak. The mean frequency of the skewed-Gaussian dominant peak is given analytically by~\cite{Hensh:2024onv}
\begin{equation}
 f_{2m}=F_2+W_2\sqrt{\frac{2}{\pi}}\,\frac{\alpha_2}{\sqrt{1+\alpha_2^2}} .
 \label{eq:skew_mean}
\end{equation}
Posterior distributions are sampled via ensemble Markov chain Monte Carlo~\cite{Huang:2022mqp,Hensh:2024onv}. Independent four-chain refits across all 82 calibrated models converge cleanly (median offset $-3.4\,\mathrm{Hz}$ relative to the tabulated $f_{2m}$ values of Ref.~\cite{HuangBaiotti2026}).

\section{Numerical-Relativity Dataset}
\label{sec:nr_dataset}

Our numerical-relativity (NR) catalog comprises 100 equal-mass binaries (95 evolved with thermal index $\Gamma_{\rm th}=2$ and five matched runs at $\Gamma_{\rm th}=1.6$) spanning hadronic EOSs (APR4, GNH3, H4, SLy, ChEFT, Togashi), quark--hadron crossovers and hybrids (ALF2, QHC19, QHC21), statistical EOSs, polytropes ($\Gamma=2$), and cold first-order phase-transition (1PT) models~\cite{Takami2015,Rezzolla:2016nxn,Huang:2022mqp,Hensh:2024onv,HuangBaiotti2026}. Statistical EOSs sample the multi-messenger credible regions of Refs.~\cite{Han:2022rug,Huang:2026jgl} and are evolved from $45\,\mathrm{km}$ irrotational initial data~\cite{Gourgoulhon2001} using general-relativistic hydrodynamics~\cite{Radice2014MNRAS,Radice:2013xpa,EinsteinToolkit:2023_05} on seven mesh-refinement levels~\cite{ErikSchnetter_2004} with $231\,\mathrm{m}$ finest spacing and hybrid thermal pressure $P=P_{\rm c}+(\Gamma_{\rm th}-1)\rho\varepsilon_{\rm th}$ (where $\rho$ is the rest-mass density and $\varepsilon_{\rm th}=\varepsilon-\varepsilon_{\rm c}$ is the specific thermal internal energy~\cite{Huang:2022mqp}). Earlier hadronic and polytropic evolutions come from Refs.~\cite{Takami2015,Rezzolla:2016nxn}.

\begin{figure}[tbp]
\centering
\includegraphics[width=\columnwidth]{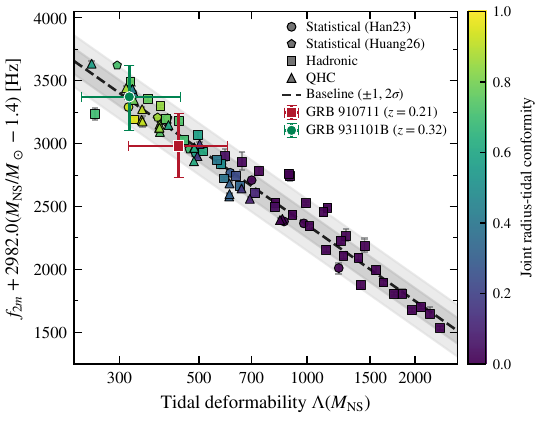}
\caption{Baseline $f_2$--$\Lambda$ relation. Points show all 82 $\Gamma_{\rm th}=2$ models after removing the fitted mass slope, grouped into hadronic, QHC, and statistical EOS sets and colored by the joint radius--tidal conformity score~\cite{HuangBaiotti2026}. Dashed line and gray bands mark the best-fit and $\pm1\sigma$ ($102\,\mathrm{Hz}$), $\pm2\sigma$ scatter. Red and green markers show the simultaneous joint two-mode posteriors for GRB~910711 ($z=0.21$) and GRB~931101B ($z=0.32$).}
\label{fig:S2_f2_lambda}
\end{figure}

Within the $\Gamma_{\rm th}=2$ ensemble, 82 models define the $f_2$ peak in the gravitational-wave spectrum~\cite{HuangBaiotti2026} (Fig.~\ref{fig:S2_f2_lambda}) and 76 yield verified quasi-radial tracks (sharing 68 models in common), while four of the five $\Gamma_{\rm th}=1.6$ runs also yield stable radial spectra (giving the 80 spectra in Fig.~\ref{fig:S1_f0_spectra}). The remaining 20 binaries absent from Fig.~\ref{fig:S1_f0_spectra} consist of $\Gamma=2$ older runs lacking saved $\rho_{\max}$ or $\alpha_{\min}$ data, along with prompt-collapsing cases.

\section{Likelihood and Posterior corner}
\label{sec:calibration}

\subsection{Independent mode calibrations and covariance}

With design vector $\mathbf x=(1,x_M,x_\Lambda)^\top$, $x_M=M_{\rm NS}/M_\odot-1.4$, and $x_\Lambda=\ln(\Lambda/272)$, the 82-model conformity-weighted $f_2$ fit~\cite{HuangBaiotti2026} gives $\bm{\beta}_2=(3487.3\pm36.5,\,-2982.0\pm407.4,\,-871.0\pm124.8)^\top\,\mathrm{Hz}$ ($\sigma_{f_2}=102.31\,\mathrm{Hz}$), while equal-weight linear regression across the 76 radial tracks gives $\bm\beta_0=(1182.5\pm24.0,\,-1379.0\pm238.4,\,-176.0\pm27.8)^\top\,\mathrm{Hz}$ ($\sigma_{f_0}=107.94\,\mathrm{Hz}$). Although $\bm\beta_2$ and $\bm\beta_0$ are fitted separately rather than via a joint regression likelihood, the common 68 models exhibit a residual correlation $\rho_{20}=-0.414$, forming the $2\times2$ residual covariance $\bm\Sigma$ ordered as $(f_2,f_0)$. Extending each regression operator $\mathbf A_m$ by zero columns for absent models gives the coefficient covariance blocks
\begin{align}
\mathbf A_m^{\rm fit}&=(\mathbf X_m^\top\mathbf W_m\mathbf X_m)^{-1}\mathbf X_m^\top\mathbf W_m,\nonumber\\
\mathbf C_{mn}&=\mathrm{Cov}(\bm\beta_m,\bm\beta_n)=\Sigma_{mn}\mathbf A_m\mathbf A_n^\top ,
\label{eq:sm_coefficient_covariance}
\end{align}
with $\mathbf W_0=\mathbf I$ and $\mathbf W_2=\mathrm{diag}(w_{\Lambda,i})$ (the tidal-conformity weights $w_{\Lambda,i}$). Predictive covariance at $\mathbf x_k$ is $T_{mn,k}=\Sigma_{mn}+\mathbf x_k^\top\mathbf C_{mn}\mathbf x_k$. The resulting six-dimensional coefficient covariance and the four-dimensional burst posteriors are shown in Appendix~\ref{sec:corner_diagnostics}.

\subsection{Joint two-mode likelihood}

We draw $1.5\times10^5$ weighted EOS realizations from Ref.~\cite{Huang:2026jgl} with $M_{\rm tot}\sim U[2.00,3.25]\,M_\odot$ and apply Eq.~\eqref{eq:thresholds} (where $\Delta M_{\rm rad}\sim U[0.05,0.10]\,M_\odot$ accounts for gravitational-wave energy loss and dynamical ejecta), retaining $18{,}879$ HMNS binaries. Paired with $z\sim U[0,1.2]$, this defines the prior $\pi(\theta)$ over $\theta=(M_{\rm NS},\Lambda,z)$. Given observed QPO frequencies $\bm{\nu}=(\nu_2,\nu_0)^\top$ with errors $(\sigma_{\nu_2},\sigma_{\nu_0})$~\cite{Chirenti:2023dzl}, baseline $\bar{\mathbf f}=\bm\beta^\top\mathbf x$ [$\bm\beta=(\bm\beta_2,\bm\beta_0)$], and shift $\bm\Delta=(\Delta f_2,0)^\top$, the observed-frame likelihood is
\begin{equation}
\mathcal L(\theta,\Delta f_2,\bm\beta)=\frac{(1+z)^2}{2\pi\sqrt{\det\mathbf V}}
\exp\!\left(-\tfrac12\mathbf d^\top\mathbf V^{-1}\mathbf d\right),
\label{eq:sm_likelihood}
\end{equation}
where $\mathbf d=(1+z)\bm\nu-\bar{\mathbf f}-\bm\Delta$ and $\mathbf{V}=\bm\Sigma+(1+z)^2\mathrm{diag}(\sigma_{\nu_2}^2,\sigma_{\nu_0}^2)$.

Setting $\Delta f_2=0$ yields the simultaneous $(M_{\rm tot},\Lambda,z)$ posteriors without double-counting $\nu_0$. Allowing $\Delta f_2\sim U[-1600,1600]\,\mathrm{Hz}$, marginalizing $\theta_e$ per burst, and averaging over the shared Gaussian coefficient distribution $\bm\beta$ gives the common-shift posterior
\begin{align}
L_e(\Delta f_2,\bm\beta)&=\int \mathcal L_e(\theta_e,\Delta f_2,\bm\beta)\pi(\theta_e)\,d\theta_e,\nonumber\\
p(\Delta f_2\mid\{\bm\nu_e\})&\propto\pi(\Delta f_2)\,\mathbb E_{\bm\beta}\!\left[\prod_{e=1}^2 L_e(\Delta f_2,\bm\beta)\right],
\label{eq:sm_posterior}
\end{align}
evaluated by randomized Sobol quadrature.

\subsection{Posterior corner}
\label{sec:corner_diagnostics}

\begin{figure*}[tbp]
\centering
\includegraphics[width=0.82\textwidth]{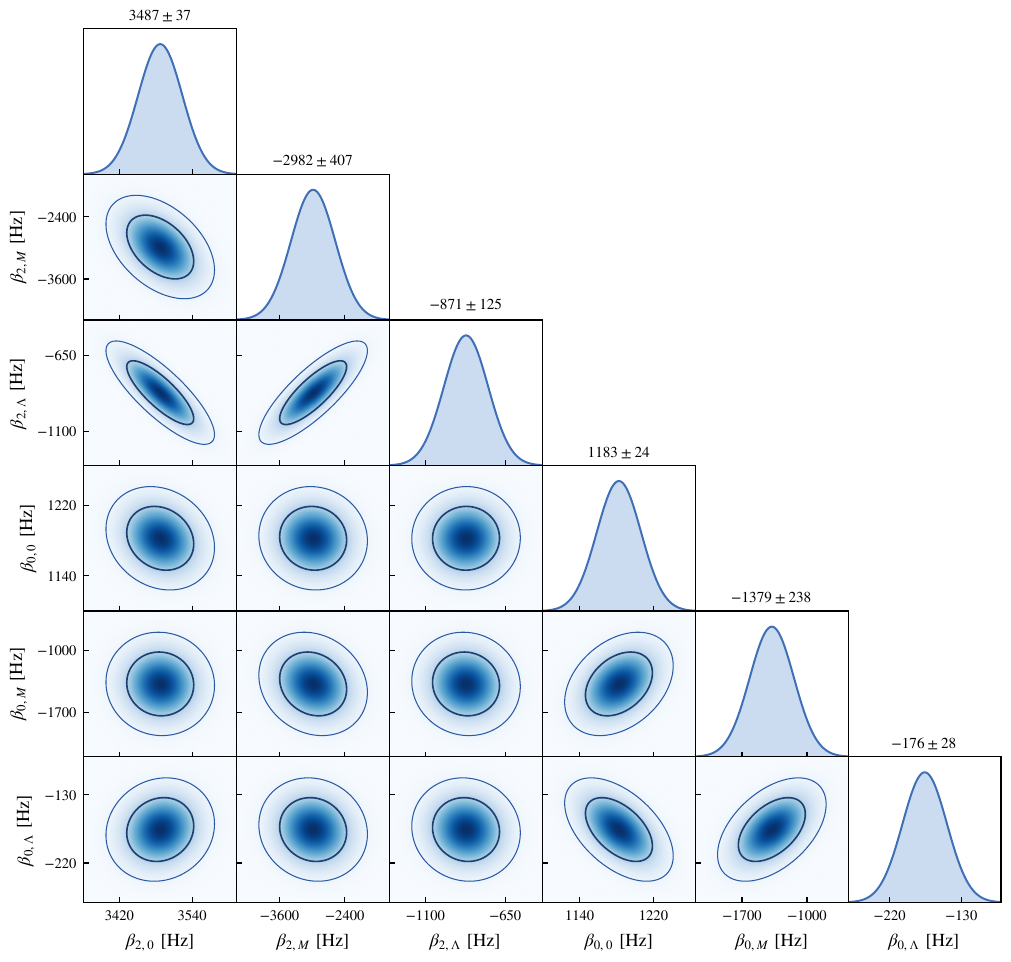}
\caption{Six-dimensional Gaussian covariance of $(\bm\beta_2,\bm\beta_0)$ from Eq.~\eqref{eq:sm_coefficient_covariance}, showing marginal mean $\pm1\sigma$ uncertainties (in Hz) on the diagonal and continuous two-dimensional densities with $68\%$ and $95\%$ contours below.}
\label{fig:S_regression_corner_6d}
\end{figure*}

\begin{figure*}[tbp]
\centering
\includegraphics[width=0.82\textwidth]{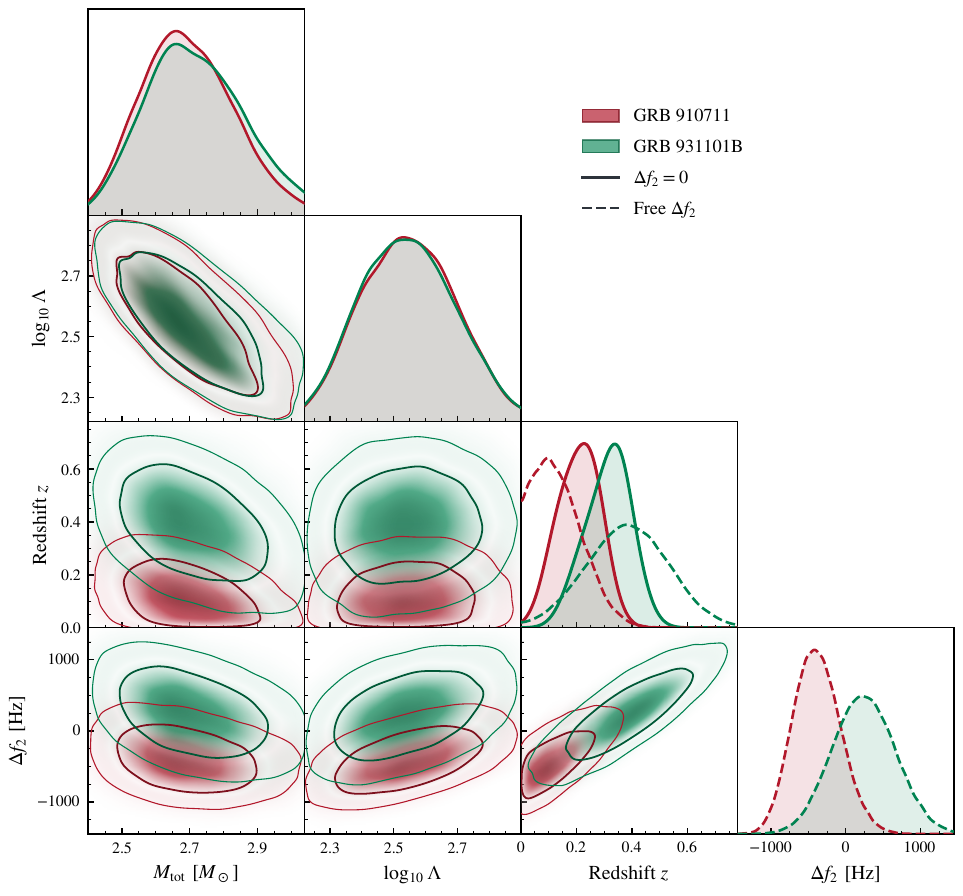}
\caption{Four-dimensional free-shift joint posterior distributions over $(M_{\rm tot},\log_{10}\Lambda,z,\Delta f_2)$ for GRB~910711 (red) and GRB~931101B (green) under the equal-weight radial calibration and the HMNS stability bracket. Lower-triangle panels show continuous two-dimensional posterior densities with $68\%$ and $95\%$ credible contours after marginalizing residual scatter, regression-coefficient covariance, QPO frequency uncertainties, and the EOS-informed stability prior. In the redshift diagonal panel, solid curves show the $\Delta f_2=0$ posterior and dashed curves show free-$\Delta f_2$ marginalization, matching Fig.~\ref{fig:redshift_eiso}(a). In the bottom-right panel, dashed curves show the single-burst marginal posteriors for $\Delta f_2$.}
\label{fig:S_corner_4d}
\end{figure*}

Figure~\ref{fig:S_regression_corner_6d} shows the six-dimensional Gaussian covariance of the regression coefficients $(\bm\beta_2,\bm\beta_0)$ from Eq.~\eqref{eq:sm_coefficient_covariance}. Figure~\ref{fig:S_corner_4d} shows the four-dimensional free-$\Delta f_2$ posteriors over $(M_{\rm tot},\log_{10}\Lambda,z,\Delta f_2)$ for both bursts. Along the EOS-informed HMNS mass band, $M_{\rm tot}$ and $\log_{10}\Lambda$ remain tightly anti-correlated, while $\log_{10}\Lambda$ and $z$ are nearly independent because $z$ is anchored primarily by $\bar f_0$ once $\Delta f_2$ is free. Two degeneracies directly shape the inferred offset $\Delta f_2=(1+z)\nu_2-\bar f_2$. At fixed observed $\nu_2$, a higher redshift raises the source-frame frequency $(1+z)\nu_2$ while a larger $\Lambda$ lowers the baseline $\bar f_2$, so both $z$ and $\log_{10}\Lambda$ correlate positively with $\Delta f_2$.

\section{BATSE TTE Reproduction and Null Tests}
\label{sec:batse_repro}

\begin{figure*}[tbp]
\centering
\includegraphics[width=0.84\textwidth]{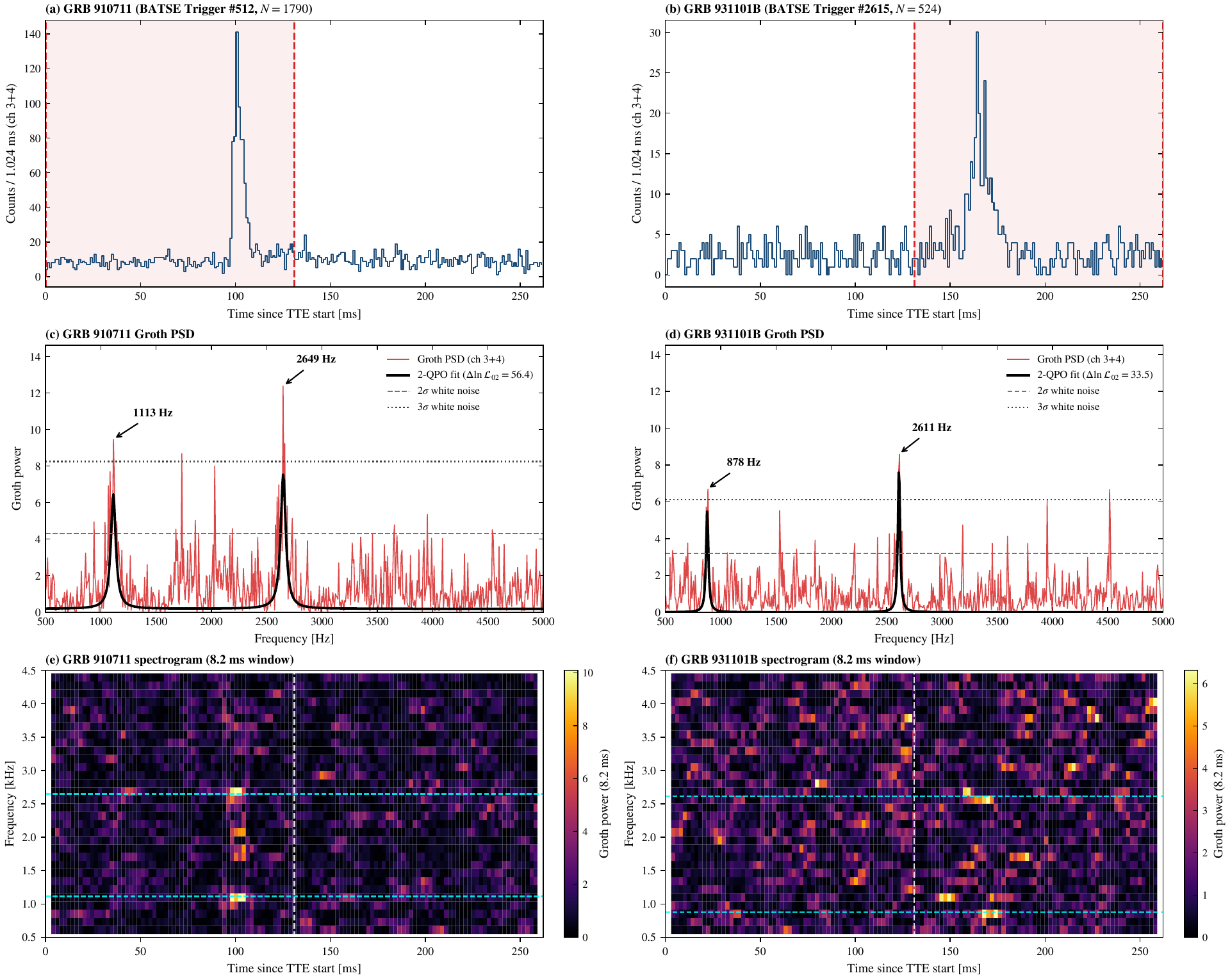}
\caption{Independent reproduction of the BATSE TTE light curves (top, $1.024\,\mathrm{ms}$ bins, channels 3+4), Groth power spectra with two-QPO maximum-likelihood fits (middle), and $8.192\,\mathrm{ms}$ sliding spectrograms (bottom) for GRB~910711 (left) and GRB~931101B (right). Shaded regions mark the active $131.072\,\mathrm{ms}$ segments.}
\label{fig:S2_batse}
\end{figure*}

We verify HEASARC BATSE Time-Tagged Event FITS and ASCII records for BATSE triggers 512 (GRB~910711) and 2615 (GRB~931101B) recorded by the eight Large Area Detector modules, finding microsecond timestamp agreement and exact photon energy-channel matching across BATSE's four energy channels ($1\text{--}4$). Analyzing $>100\,\mathrm{keV}$ channels 3+4 in $0.131072\,\mathrm{s}$ windows ($2\,\mu\mathrm{s}$ bins, $\Delta f=7.629\,\mathrm{Hz}$) with the count-normalized Groth likelihood~\cite{Groth1975} and ensemble Markov chain Monte Carlo reproduces all published QPO frequencies (Fig.~\ref{fig:S2_batse}).
\begin{itemize}
\item GRB~910711 ($[0,131.072]\,\mathrm{ms}$, $N=1790$) gives $\nu_0=1112.5^{+7.2}_{-8.5}\,\mathrm{Hz}$, $\nu_2=2648.9^{+5.8}_{-7.2}\,\mathrm{Hz}$, full-segment $\mathrm{rms}=28\text{--}30\%$, and $\Delta\ln\mathcal L_{02}=56.44$ ($\log_{10}B_{20}=16.66$).
\item GRB~931101B ($[131.072,262.144]\,\mathrm{ms}$, $N=524$) gives $\nu_0=877.9^{+6.1}_{-7.4}\,\mathrm{Hz}$, $\nu_2=2610.9^{+5.1}_{-6.4}\,\mathrm{Hz}$, full-segment $\mathrm{rms}=33\text{--}38\%$, and $\Delta\ln\mathcal L_{02}=33.51$ ($\log_{10}B_{20}=6.07$).
\end{itemize}
Our full-segment fractional rms amplitudes ($28\text{--}38\%$) are slightly lower than the $30\text{--}47\%$ values reported in Refs.~\cite{Chirenti:2023dzl,Guedes:2024zkh} because they are normalized to the total photon counts in each segment (including steady background), rather than to background-subtracted burst counts alone. Fitting each burst light curve with a smooth pulse plus background and simulating $300$ inhomogeneous Poisson realizations yields zero exceedances of the observed $\Delta\ln\mathcal L_{02}$ in either burst.

\section{Quality-Factor Analysis and Double-Peak Tests}
\label{sec:log_psd_Q}

\subsection{Logarithmic quality factor and matched-noise injection}

\begin{figure*}[tbp]
\centering
\includegraphics[width=0.72\textwidth]{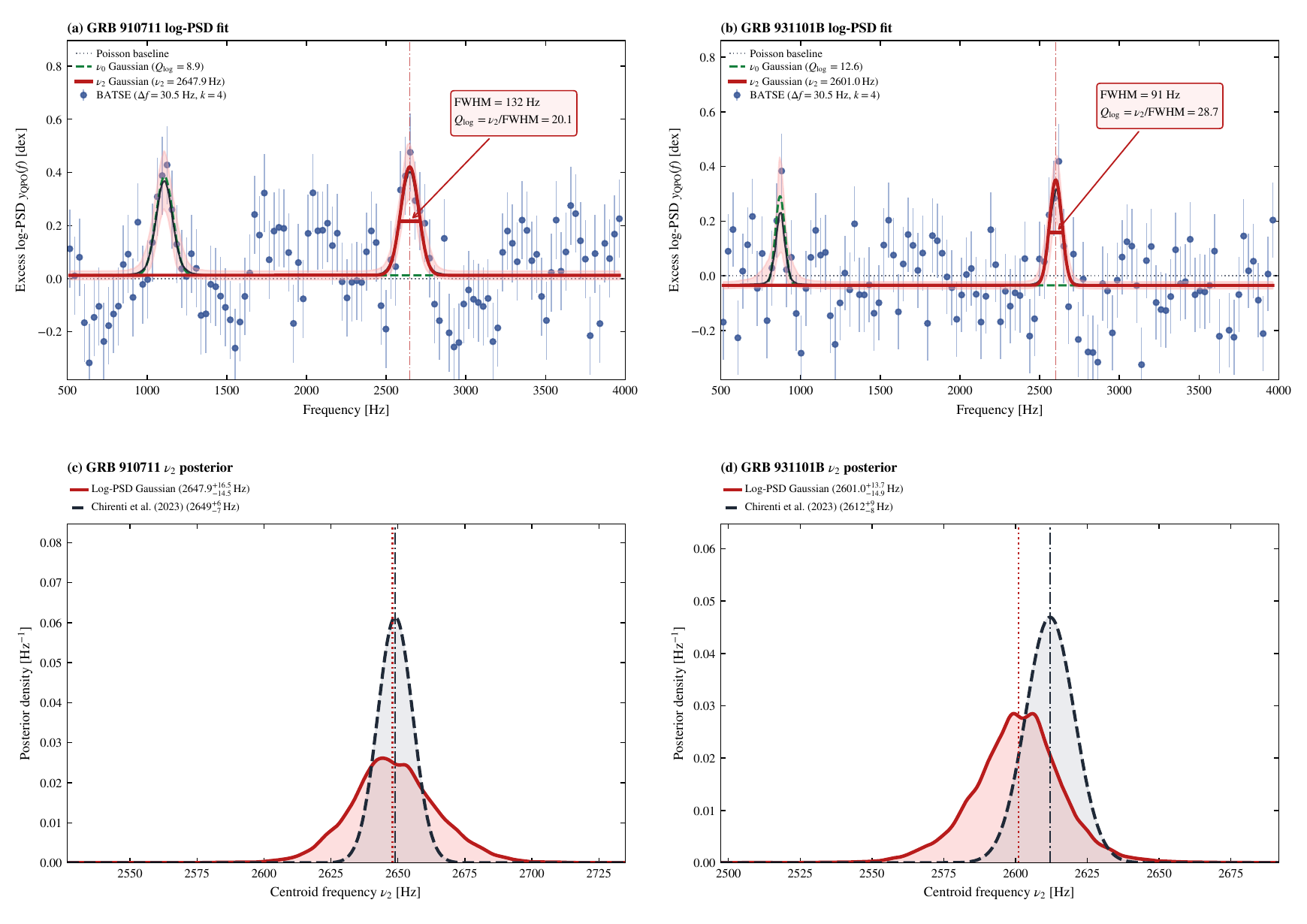}
\caption{Log-PSD symmetric Gaussian fits (top, $k=4$ rebinned) and marginalized $\nu_2$ posteriors (bottom, versus Ref.~\cite{Chirenti:2023dzl}) for GRB~910711 (left) and GRB~931101B (right).}
\label{fig:S5_log_psd}
\end{figure*}

Published BATSE QPO widths are measured in linear power ($Q_{\rm lin}\approx51,\,93$)~\cite{Chirenti:2023dzl}, whereas post-merger gravitational-wave spectra are standardly analyzed in the logarithmic effective-strain coordinate $\tilde h_{\rm eff}(f)=\log_{10}[2\tilde h(f)f^{1/2}]$ of Eq.~\eqref{eq:strain_spectrum}~\cite{Huang:2022mqp}. To compare them on the same scale, we define the corresponding effective linear power for both datasets,
\begin{align}
 P_{\rm QPO}(f)&=4\langle|\tilde c(f)|^2\rangle_k\,f,\qquad
 y_{\rm QPO}(f)=\frac12\log_{10}\!\left[\frac{P_{\rm QPO}(f)}{P_{\rm bg}(f)}\right],\nonumber\\
 P_{\rm GW}(f)&=\left\langle 10^{2\tilde h_{\rm eff}(f)}\right\rangle_k
 =\left\langle 2\left(|\tilde h_+(f)|^2+|\tilde h_\times(f)|^2\right)f\right\rangle_k ,
 \label{eq:sm_logpsd}
\end{align}
where $\tilde c(f)$ is the Fourier transform of the mean-subtracted, $0.25$-Tukey-windowed BATSE photon counts over $T_{\rm BATSE}=0.131072\,\mathrm{s}$ ($\Delta f=7.629\,\mathrm{Hz}$), $P_{\rm bg}(f)=4N_{\rm tot}\Delta t^2 f$ is the theoretical Poisson white-noise baseline, and $\langle\cdot\rangle_k$ denotes rebinning over $k=4$ adjacent frequency bins ($\Delta f_{\rm reb}=30.52\,\mathrm{Hz}$) to suppress single-bin noise. For NR waveforms, we apply a $0.15$ Tukey taper on the post-merger segment $t\ge t_m+5\,\mathrm{ms}$ (and $t\ge t_m$ for comparison) and zero-pad to $T_{\rm BATSE}$ prior to $k=4$ rebinning so both datasets share identical frequency resolution. Defining the logarithmic quality factor via the full width at half maximum as $Q_{\log}\equiv\nu_2/\mathrm{FWHM}$ (and analogously $Q_{\rm tip}\equiv f_2/\mathrm{FWHM}_{\rm tip}$ for noise-added NR spectra, referring to the visible peak tip above the noise floor), symmetric Gaussian fits to the BATSE excess log-spectra $y_{\rm QPO}(f)$ yield $Q_{\log}=20.1^{+6.4}_{-4.7}$ ($\mathrm{FWHM}=132^{+40}_{-32}\,\mathrm{Hz}$) for GRB~910711 and $Q_{\log}=28.7^{+12.8}_{-8.0}$ ($\mathrm{FWHM}=91^{+35}_{-28}\,\mathrm{Hz}$) for GRB~931101B (Fig.~\ref{fig:S5_log_psd}).

\begin{figure*}[tbp]
\centering
\includegraphics[width=0.76\textwidth]{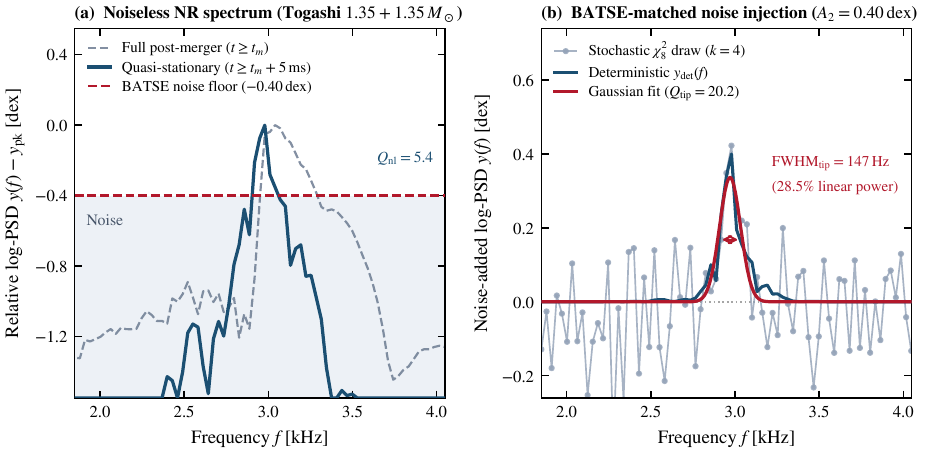}
\caption{BATSE-matched noise injection for a representative hadronic waveform (Togashi $1.35+1.35\,M_\odot$, $\Gamma_{\rm th}=2$). (a) Noiseless log-PSD relative to peak for the full post-merger window ($t\ge t_m$, dashed gray) and the delayed window ($t\ge t_m+5\,\mathrm{ms}$, solid blue, noiseless $Q_{\rm nl}=5.4$). The horizontal dashed red line and shaded band mark the BATSE noise floor ($0.40\,\mathrm{dex}$ below peak). (b) Noise-added excess log-spectrum for the $t\ge t_m+5\,\mathrm{ms}$ window at prominence $A_2=0.40\,\mathrm{dex}$, showing the deterministic noise-averaged profile $y_{\rm det}(f)$ (solid blue), one random $k=4$ rebinned realization $y_{\rm MC}(f)$ from Eq.~\eqref{eq:sm_noise_mc} (gray circles), and the symmetric Gaussian fit to $y_{\rm det}(f)$ (solid red), giving $\mathrm{FWHM}_{\rm tip}=147\,\mathrm{Hz}$ (red double arrow) and $Q_{\rm tip}=20.2$.}
\label{fig:S4_nr_demo}
\end{figure*}

To inject BATSE-level white noise into each NR spectrum at the observed prominence $A_2=0.40\,\mathrm{dex}$, we set $P_{\rm noise}=P_{\rm pk}/(10^{2A_2}-1)$ (where $P_{\rm pk}$ is the peak of $P_{\rm GW}(f)$) and construct the excess log-spectrum in exact analogy to $y_{\rm QPO}(f)$. This gives the deterministic expectation $y_{\rm det}(f)=\tfrac12\log_{10}[1+P_{\rm GW}(f)/P_{\rm noise}]$ and stochastic $k=4$ noncentral $\chi^2_8$ realizations $y_{\rm MC}(f)=\tfrac12\log_{10}[P_{\rm MC}(f)/P_{\rm noise}]$, where
\begin{align}
 P_{\rm MC}(f)&=\frac14\sum_{j=1}^4\left[\left(\sqrt{P_{\rm GW}(f)}+n_{R,j}\right)^2+n_{I,j}^2\right],\nonumber\\
 n_{R,j},n_{I,j}&\sim\mathcal N\!\left(0,\frac{P_{\rm noise}}{2}\right),
 \label{eq:sm_noise_mc}
\end{align}
whose half-height isolates only the upper peak above $28.5\%$ peak linear power (Fig.~\ref{fig:S4_nr_demo}). Across all 100 simulations on $t\ge t_m+5\,\mathrm{ms}$, this raises the noiseless median ($Q_{\rm nl}=5.5\text{--}9.0$) to $Q_{\rm tip}=18.0\,[8.8,29.3]$, consistent with the observed BATSE quality factors (Fig.~\ref{fig:S6_nr_Q}).

\subsection{Quality factor under \texorpdfstring{$f_2$}{f2} evolution and secondary-peak search}

\begin{figure*}[tbp]
\centering
\includegraphics[width=0.90\textwidth]{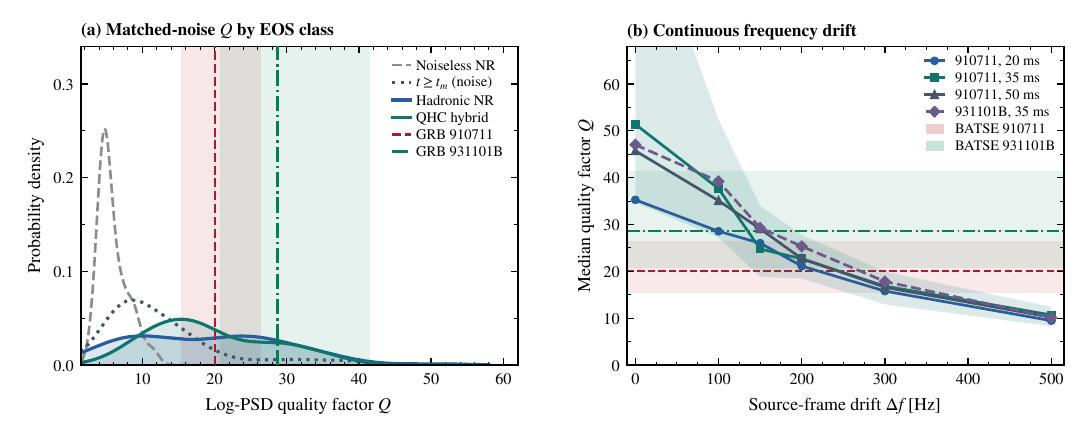}
\caption{Matched-noise quality-factor analysis. (a) Kernel densities of matched-noise $Q_{\rm tip}$ for NR EOS classes compared with noiseless $1.5$-dex spectra and BATSE $Q_{\log}$ thresholds ($20.1$ and $28.7$). (b) Monte Carlo median quality factor $Q$ versus source-frame linear drift $\Delta f$ (source frame) for burst-duration and redshift templates, crossing the two burst medians near $150\text{--}220\,\mathrm{Hz}$ and exiting their $68\%$ bands by $250\text{--}300\,\mathrm{Hz}$.}
\label{fig:S6_nr_Q}
\end{figure*}

To quantify how time-varying $f_2(t)$ evolution degrades the measured quality factor, we pass synthetic waveforms $h_{\rm temp}(t)=A(t)\cos[2\pi\int_0^t f(t')\,dt']$ through the same $0.40\,\mathrm{dex}$ matched-noise procedure above. The amplitude envelope is $A(t)=e^{-t/\tau_{\rm damp}}(1-e^{-t/\tau_{\rm rise}})$ ($\tau_{\rm rise}=0.5\,\mathrm{ms}$), with observer-frame instantaneous frequencies
\begin{align}
 f_{\rm drift}(t)&=f_{\rm before}+\frac{\Delta f_{\rm src}}{1+z}\frac{t}{T_{\rm obs}},\nonumber\\
 f_{\rm step}(t)&=f_{\rm before}+\frac{\Delta f_{\rm PT}}{2(1+z)}\left[1+\tanh\!\left(\frac{t-t_{\rm step}}{\tau_{\rm tr}}\right)\right],
 \label{eq:sm_phase_models}
\end{align}
where $f_{\rm before}=2600\,\mathrm{Hz}$, $\tau_{\rm tr}=1.0\,\mathrm{ms}$, and $\Delta f_{\rm src}$ and $\Delta f_{\rm PT}$ denote the source-frame drift and phase-transition jump. For continuous linear drift ($\tau_{\rm damp}=0.7\,T_{\rm obs}$, $T_{\rm obs}=20\text{--}50\,\mathrm{ms}$, $z=0.21,0.32$), the matched-noise quality factor drops below the observed BATSE values near $\Delta f_{\rm src}\sim200\text{--}300\,\mathrm{Hz}$ [Fig.~\ref{fig:S6_nr_Q}(b)], restricting continuous in-window drift to $\lesssim200\,\mathrm{Hz}$. For delayed step jumps ($\tau_{\rm damp}=12\,\mathrm{ms}$, $\Delta f_{\rm PT}=250\text{--}800\,\mathrm{Hz}$), comparable pre- and post-transition emission either merges into a broad low-$Q$ peak ($Q\le6\text{--}10$) or splits into two resolved peaks separated by $\Delta f_{\rm PT}/(1+z)$.

To test directly for a resolved secondary upper peak in the BATSE data, we extend the two-QPO Groth model ($\nu_0$ and $\nu_2$) to three Lorentzians by adding a secondary upper peak $\nu_{2b}$, scanned on a $50\,\mathrm{Hz}$ grid across $[2000,4200]\,\mathrm{Hz}$ outside $\pm200\,\mathrm{Hz}$ of $\nu_2$. Null distributions are calibrated with $200$ burst-specific Monte Carlo simulations containing only $\nu_0$ and $\nu_2$ (both stationary and with phase diffusion matching the observed peak width), confirming no significant secondary upper peak in either burst ($p=0.124$ for GRB~910711 and $p=0.801$ for GRB~931101B). Detection sensitivity is calibrated by injecting synthetic secondary peaks with random phase at the redshifted separations of Ref.~\cite{Weih2020} ($+463$ and $+424\,\mathrm{Hz}$ for $z=0.21,0.32$), comparing equal-amplitude ($\eta=m_{2b}/m_2=1.0$) and weaker ($\eta=0.6$) companions under both fixed primary amplitude ($m_2$) and conserved total upper-mode modulation power ($m_2^2+m_{2b}^2$). For equal-amplitude companions ($\eta=1.0$), localized detection power reaches $86\%$ and $79\%$ at fixed primary amplitude (or $52\%$ and $46\%$ when total upper-mode modulation power is conserved), dropping to $26\%$ and $19\%$ (or $15\%$ and $10\%$ under conserved power) for weaker companions ($\eta=0.6$).

\section{Phase-Transition Comparisons and Systematic Robustness}
\label{sec:sensitivity}

\subsection{Classification of literature phase-transition models}

In Fig.~\ref{fig:1pt_exclusion}(b), literature phase-transition models are grouped into strong merger-triggered 1PTs (bold) and weak, mild mixed-phase, or pre-merger cases (thin). Depending on how each study reports its frequencies, shifts are measured against two reference baselines.
\begin{itemize}
\item \textit{Published hadronic baselines.} Shifts from Bauswein \textit{et al.}~\cite{Bauswein2019} (seven Maxwell hybrid EOSs with zero-temperature jumps $\Delta n_B=0.19\text{--}0.76\,n_0$, including a benchmark strong model at $+448\,\mathrm{Hz}$), Blacker \textit{et al.}~\cite{Blacker2020} (binaries above transition onset at $+239\text{--}355\,\mathrm{Hz}$ in bold versus near-onset runs down to $+24\,\mathrm{Hz}$ in thin), and Prakash \textit{et al.}~\cite{Prakash2021} (mild Gibbs mixed-phase models at $+40\text{--}230\,\mathrm{Hz}$ in thin) are plotted directly relative to each paper's own hadronic reference.
\item \textit{Our Eq.~\eqref{eq:joint_plane} baseline.} For Weih \textit{et al.}~\cite{Weih2020} ($M_{\rm tot}=2.64\,M_\odot$, $\Lambda=1043$), the early hadronic ($2.53\,\mathrm{kHz}$) and late hybrid ($3.09\,\mathrm{kHz}$) peaks map to $-25$ and $+535\,\mathrm{Hz}$. For the 232 non-collapsing Maxwell hybrid models of Blacker and Bauswein~\cite{BlackerSurvey2025}, strong merger-triggered transitions ($\Delta n_B\ge0.6\,n_0$, bold, $-38$ to $+835\,\mathrm{Hz}$) are separated from the full survey covering weak transitions ($\Delta n_B=0.2\,n_0$, further softened at $T\simeq40\text{--}50\,\mathrm{MeV}$), intermediate jumps, and pre-merger hybrid stars (thin, down to $-301\,\mathrm{Hz}$).
\end{itemize}

\subsection{Modeling systematics}
\label{sec:transfer_checks}

Because our NR catalog consists of equal-mass binaries, we assess how binary mass asymmetry ($q=M_2/M_1<1$) shifts $f_2$ at fixed total mass using the unequal-mass post-merger fits of Breschi \textit{et al.}~\cite{Breschi2024} and Topolski, Tootle, and Rezzolla~\cite{Topolski2024}. Evaluated across our multi-messenger EOS posterior at $M_{\rm tot}=2.70\,M_\odot$ using each EOS's unequal-mass tidal deformabilities $\Lambda(M_1)$ and $\Lambda(M_2)$ in the binary tidal coupling parameter $\kappa_2^T$ (which increases by $+1\text{--}6\%$ over $q=0.75\text{--}0.90$, far smaller than the EOS prior width and partly canceled in two-mode inference by the corresponding $\Lambda$ scaling of $\bar f_0$), moderate asymmetry lowers $f_2$ with medians of $-8$ to $-58\,\mathrm{Hz}$ in Ref.~\cite{Breschi2024} ($-83\,\mathrm{Hz}$ at $q=0.70$) and $-84$ to $-143\,\mathrm{Hz}$ in Ref.~\cite{Topolski2024}. Allowing a characteristic downward shift of $\Delta f_{2,q}=-50$ to $-100\,\mathrm{Hz}$ relaxes our $95\%$ common-shift upper bound linearly from $+283\,\mathrm{Hz}$ to $+336\text{--}386\,\mathrm{Hz}$. Quantifying any phase-transition shift $\Delta f_0$ in the quasi-radial mode itself will require dedicated finite-temperature phase-transition simulations.

\clearpage

\bibliographystyle{apsrev4-2}
\bibliography{re}

\end{document}